\documentclass[%
reprint,
amsmath,amssymb,
aps,
]{revtex4-2}

\usepackage{graphicx}
\usepackage{dcolumn}
\usepackage{bm}

\begin{document}
	
	\title{Rotating horizon thermodynamics with shear work}
	
	\author{T. L. Campos}
	\email{thiagocampos@cbpf.br}
	\affiliation{%
		Centro Brasileiro de Pesquisas Físicas, Rua Dr. Xavier Sigaud 150, 22290-180 Rio de Janeiro, RJ, Brazil
	}%
	
	
	\begin{abstract}
		We extend horizon thermodynamics to rotating Kerr--Schild horizons on maximally symmetric backgrounds with an arbitrary radial mass function. Within the covariant phase space formalism, we derive the generalized Misner--Sharp mass $U=r_h/2$ on the horizon. The quasi-local first law $dU=T\,dS-P\,dV+X\,dY$ includes the shear work $X\,dY$ from a variation in horizon eccentricity~$Y$. For Kerr--AdS, the thermodynamic-geometric volume mismatch in the standard first law and its failure in Hawking's rotating frame at infinity play analogous roles in capturing the horizon's oblate deformation.
	\end{abstract}
	
	\maketitle
	
	
	\section{Introduction}
	\label{sec:introduction}
	Through covariant phase space, the Iyer--Wald formalism provides a variational derivation of the traditional first law of black-hole thermodynamics~\cite{bardeen1973four} for any diffeomorphism-invariant Lagrangian theory, identifying entropy as a Noether charge~\cite{wald1993black,iyer1994some}. Over the past decades, this framework has been extended well beyond asymptotically flat spacetimes to accommodate (anti-)de Sitter black holes and extended phase spaces~\cite{xiao2024extended,campos2025black,gao2024general,chen2026black}. Because it ties the horizon entropy variation to asymptotic boundary charges, the original formulation is inherently global.
	
	By contrast, quasi-local formulations of gravitational thermodynamics have a long history in general relativity~\cite{penrose1982some,hayward1994general,hayward1996gravitational,hayward1998unified,hayward2009local,aguirregabiria2001energy,visser2014physical,faraoni2015cosmological}. Within this realm, horizon thermodynamics establishes that the geometry in a neighborhood of a static, spherically symmetric horizon satisfies the first law $dU = T\,dS - P\,dV$, where the internal energy is given by the Misner--Sharp mass~$U$~\cite{misner1964relativistic}, which evaluates to~$r_h/2$ on the horizon~\cite{padmanabhan2002classical}. A key feature of this prescription is that it does not rely on a particular matter model, holding completely off-shell, with the Einstein field equations entering afterward to identify the geometric pressure with the radial matter stress.
	
	In a recent work~\cite{campos2027quasilocal}, we generalized horizon thermodynamics to the Kerr--Newman black hole via the first law $dU = T\,dS - P\,dV + X\,dY$, where $X\,dY$ is the shear work arising from a variation in the horizon eccentricity parameter~$Y$, and $U$ is a generalized Misner--Sharp mass that retains the simple form $r_h/2$. Although extensions of horizon thermodynamics to rotating configurations were previously investigated~\cite{kothawala2007einstein,hansen2016criticality,chen2017modified,chen2019modifying,jawad2018thermodynamic,villalba2020kerr,fernandez2026penrose}, two features distinguish the construction of Ref.~\cite{campos2027quasilocal}: (i) the interpretation of~$V$ as the Euclidean horizon volume is thoroughly preserved; and (ii) the internal energy~$U$ is tied to the Iyer--Wald formalism through a recent off-shell approach in the Einstein--Hilbert sector~\cite{jaraba2026quasi}. 
	
	In this Letter, we demonstrate that this structure holds for stationary rotating Kerr--Schild horizons on maximally symmetric backgrounds (anti-de Sitter, Minkowski, or de Sitter) with an arbitrary radial mass function (a G\"urses--G\"ursey profile~\cite{gurses1975lorentz}). To this end, we first propose a generalization of the Misner--Sharp mass within the covariant phase space formalism, which once again takes the remarkably simple form $U = r_h/2$ at the horizon. Building on this result, we establish an internal-energy representation obeying the Euler relation $U = 2TS - 3PV$, and then pass to the enthalpy representation $H \equiv U + PV$, since the geometric volume $V = V(S,Y)$ is not an independent thermodynamic coordinate (as in spherically symmetric horizon thermodynamics~\cite{padmanabhan2002classical}). To test the framework against established results, we analyze the Kerr--anti-de Sitter (Kerr--AdS) limit and show that both the thermodynamic-geometric volume mismatch in the standard first law~\cite{gibbons2005first,cvetivc2011black,dolan2011pressure,dolan2011compressibility} and its failure in Hawking's rotating frame at infinity~\cite{hawking1999rotation,campos2024generating} combine with the traditional rotational work to yield $-P_{\mathrm{rot}}\,dV + X\,dY$, where $P_{\mathrm{rot}} \equiv P - P_\Lambda$ is the rotational contribution to the pressure, and $P_\Lambda \equiv -\Lambda/(8\pi)$. Finally, by examining the induced horizon metric, we verify directly that variations in~$Y$ at fixed entropy generate a genuine traceless (shear) oblate deformation of the horizon.
	
	Throughout this Letter, we adopt geometric units and metric signature $(-,+,+,+)$.

	
	\section{Internal energy via covariant phase space}
	\label{sec:Iyer-Wald}
	
	\subsection{General framework}
	
	In the Iyer--Wald formalism, the variation of the Hamiltonian associated with a Killing field $\xi$ reduces to an integral over the boundary of a spacelike hypersurface $\Sigma$,
	\begin{equation}
		\delta \mathcal H_{\xi}\equiv\int_{\partial \Sigma}\left(\delta \mathbf{Q}[\xi]
		-\iota_{\xi}\boldsymbol{\Theta}(\phi,\delta \phi)\right)~,
		\label{eqHbor}
	\end{equation}
	where $\phi$ represents the dynamical fields (including the metric), $\mathbf{Q}[\xi]$ is the Noether charge, and $\boldsymbol{\Theta}$ denotes the symplectic potential~\cite{wald1993black,iyer1994some}. To extract the Hamiltonian, its variation must be integrable. Here, for fixed $\xi$, we impose the stronger local integrability condition that there exists a two-form $\boldsymbol{\mathcal{B}}_\xi(\phi)$ such that
	\begin{equation}
		-\iota_{\xi}\boldsymbol{\Theta}(\phi,\delta\phi) = \delta\boldsymbol{\mathcal{B}}_\xi(\phi)~.
		\label{Eqcomp}
	\end{equation}
	
	Restricting the formalism to the gravitational sector via the Einstein--Hilbert Lagrangian, one finds that the Noether charge takes the standard Komar form,
	\begin{equation}
		Q_{\alpha\beta} = -\frac{1}{16\pi}\epsilon_{\alpha\beta\mu\nu}\nabla^\mu \xi^\nu~.
	\end{equation}
	Furthermore, within this restriction, it was recently shown in Ref.~\cite{jaraba2026quasi} that, for generalized Kerr--Schild metrics $g_{\mu\nu} = \bar{g}_{\mu\nu} + f k_\mu k_\nu$ (where $\bar{g}_{\mu\nu}$ is an arbitrary fixed background, $f$ is a scalar, and $k^\mu$ is a null geodesic vector field), Eq.~\eqref{Eqcomp} is satisfied for
	\begin{equation}
		(\mathcal{B}_\xi)_{\alpha\beta} = -\frac{1}{16\pi}\epsilon_{\alpha\beta\mu\nu}\xi^{\nu}\nabla_{\sigma}\bar{g}^{\sigma\mu}~.
	\end{equation}
	
	For a Killing field $\xi^\mu$ of $g_{\mu\nu}$, the quasi-local Hamiltonian charge associated with a closed spacelike two-surface $\mathcal S$ and a fixed Kerr--Schild background $\bar g_{\mu\nu}$ is
	\begin{equation}
		\Delta_{\bar g}\mathcal H_\xi[g]
		=-\frac{1}{8\pi}\int_{\mathcal S}
		\left(\nabla^\alpha\xi^\beta
		+\nabla_\sigma\bar g^{\sigma\alpha}\,\xi^\beta\right)
		dS_{\alpha\beta}~.
		\label{eq:DeltaH}
	\end{equation}
	Here $\nabla$ is the Levi-Civita connection of $g_{\mu\nu}$.
	
	If the background metric $\bar g_{\mu\nu}$ admits a Kerr--Schild representation on a Minkowski background $\eta_{\mu\nu}$, we follow the additive prescription of~\cite{jaraba2026quasi} to define a regularized charge by
	\begin{equation}
		\mathcal H_\xi[g]
		\equiv \Delta_{\bar g}\mathcal H_\xi[g]
		+\Delta_{\mathrm{Mink}}\mathcal H_\xi[\bar g]~.
		\label{eq:regularized-H}
	\end{equation}
	To simplify the notation, we write $\mathcal H_\xi = \mathcal H_\xi[g]$. The second term is the charge assigned to the background metric relative to Minkowski. From Eq.~\eqref{eq:DeltaH},
	\begin{equation}
		\Delta_{\mathrm{Mink}}\mathcal H_\xi[\bar g]
		=-\frac{1}{8\pi}\int_{\mathcal S}
		\left(\bar\nabla^\alpha\xi^\beta
		+\bar\nabla_\sigma\eta^{\sigma\alpha}\,\xi^\beta\right)
		d\bar S_{\alpha\beta}~,
		\label{eq:DeltaMinkHbarg}
	\end{equation}
	where $\bar\nabla$ and $d\bar S_{\alpha\beta}$ refer to $\bar g_{\mu\nu}$, and $\mathcal S$ denotes the corresponding two-surface in the background geometry. If $\bar g_{\mu\nu}$ is Minkowski, then Eq.~\eqref{eq:DeltaMinkHbarg} vanishes and \mbox{$\mathcal H_\xi = \Delta_{\mathrm{Mink}}\mathcal H_\xi[g]$}.
	
	Two particular cases, detailed in the Appendices, guide the construction below. For rotating G\"urses--G\"ursey spacetimes on a Minkowski background, evaluating Eq.~\eqref{eq:DeltaH} for the horizon-generating Killing field~$\xi$ at $r_h$ gives $\Delta_{\mathrm{Mink}}\mathcal H_\xi[g](r_h) = r_h/2 =U$. However, for $\Lambda \neq 0$, the identification of $U$ also depends on the charge assigned to the background surface~\cite{jaraba2026quasi}. To see this, consider a static, spherically symmetric spacetime over a maximally symmetric background $\bar g_{\mu\nu}$ with cosmological constant $\Lambda$ and static Killing field $t$. Its regularized charge~\eqref{eq:regularized-H} satisfies \mbox{$\mathcal H_t(r) = M_{\mathrm{MS}}[g](r) - M_{\mathrm{MS}}[\bar g](r)$}, where $M_{\mathrm{MS}}[\bar g](r) = \Delta_{\mathrm{Mink}}\mathcal H_t[\bar g](r) = \Lambda r^3/6$. Adding this background charge back to $\mathcal H_t(r)$ therefore recovers the Misner--Sharp mass. At the horizon, \mbox{$M_{\mathrm{MS}}[g](r_h) = \mathcal H_t(r_h) + \Delta_{\mathrm{Mink}}\mathcal H_t[\bar g](r_h) = r_h/2 = U$.}
	
	\subsection{Rotating horizons on maximally symmetric backgrounds}
	\label{subsec:ksads-rotating}
	
	We now consider a stationary, axisymmetric metric \mbox{$g_{\mu\nu}=\bar g_{\mu\nu}+f(r,\theta)\,k_\mu k_\nu$} over a maximally symmetric background $\bar g_{\mu\nu}$ with cosmological constant $\Lambda$. In Gibbons spheroidal coordinates $(t,r,\theta,\phi)$~\cite{gibbons2004rotating}, the background metric is
	\begin{equation}
		\begin{split}
			d\bar{s}^{2}
			&=-\frac{\Delta_\theta}{\Xi}\left(1-\frac{\Lambda r^{2}}{3}\right)dt^{2}
			+\frac{\rho^{2}}{\bar\Delta_r}\,dr^{2} \\
			&\hspace{1cm}+\frac{\rho^{2}}{\Delta_\theta}\,d\theta^{2}
			+\frac{r^{2}+a^{2}}{\Xi}\sin^{2}\theta\,d\phi^{2}~,
		\end{split}
		\label{eq:AdS_rot_bg}
	\end{equation}
	and the null geodesic one-form is given by
	\begin{equation}
		k_{\mu}dx^{\mu}
		=\frac{\Delta_\theta}{\Xi}\,dt
		+\frac{\rho^{2}}{\bar\Delta_r}\,dr
		-\frac{a\sin^{2}\theta}{\Xi}\,d\phi~,
		\label{eq:AdS_rot_k}
	\end{equation}
	where $\rho^{2}=r^{2}+a^{2}\cos^{2}\theta$, $\Delta_\theta=1+(\Lambda a^{2}/3)\cos^{2}\theta$, \mbox{$\bar\Delta_r=(r^{2}+a^{2})(1-\Lambda r^{2}/3)$,} $\Xi=1+\Lambda a^{2}/3>0$, and $a$ is the rotation parameter. Several stationary, axisymmetric black holes belong to the G\"urses--G\"ursey family, for which the Kerr--Schild profile is determined by a radial mass function $M(r)$,
	\begin{equation}
		f(r,\theta) = \frac{2rM(r)}{\rho^2}~.
		\label{eq:GG_profile_f}
	\end{equation}
	
	As $g^{rr}= \bar\Delta_r/\rho^{2}-f$, the horizon condition \mbox{$g^{rr}(r_h)=0$} yields
	\begin{equation}
		2r_h M(r_h)=(r_h^{2}+a^{2})\left(1-\frac{\Lambda r_h^{2}}{3}\right)~.
		\label{eq:AdS_rot_horizon}
	\end{equation}
	The Killing field generating the horizon at $r=r_h$ is
	\begin{equation}
		\xi=t+\Omega\varphi~, \quad
		t=\partial_t~, \quad \varphi=\partial_\phi~, \quad
		\Omega=\frac{a(1-\Lambda r_h^{2}/3)}{r_h^{2}+a^{2}}~.
		\label{eq:AdS_rot_generator}
	\end{equation}
	
	By linearity in $\xi$, the regularized energy $\mathcal E_{\mathrm{GG}} \equiv \mathcal H_t$ and angular momentum $\mathcal J_{\mathrm{GG}} \equiv -\mathcal H_\varphi$ recently obtained in Ref.~\cite{jaraba2026quasi} for the generalized G\"urses--G\"ursey metric on an AdS background extend directly to arbitrary $\Lambda$ and give the regularized charge~\eqref{eq:regularized-H} on the oblate surface $\mathcal S$ of constant $t$ and $r$ in Gibbons spheroidal coordinates:
	\begin{align}
		\mathcal H_\xi(r)
		&=\mathcal E_{\mathrm{GG}}(r)-\Omega\mathcal J_{\mathrm{GG}}(r) \notag\\
		&=\frac{1-a\Omega}{\Xi^{2}}\,M(r) +\frac{\Omega(r^{2}+a^{2})-a(1-\Lambda r^{2}/3)}{2a^{2}\Xi^{2}} \notag\\
		&\hspace{1cm}
		\times \left[(r^{2}+a^{2})\arctan(a/r)-ar\right]M'(r)~.
		\label{eq:AdS_GG_Hxi}
	\end{align}
	This expression reduces to the rotating Minkowski and spherically symmetric (A)dS charges for $\Lambda=0$ and $a=0$, respectively (see Appendices). At the horizon, Eq.~\eqref{eq:AdS_rot_generator} implies $\Omega(r_h^{2}+a^{2})-a(1-\Lambda r_h^{2}/3)=0$, so the term proportional to $M'(r_h)$ vanishes. Since $1-a\Omega=r_h^{2}\Xi/(r_h^{2}+a^{2})$, Eq.~\eqref{eq:AdS_rot_horizon} yields
	\begin{equation}
		\mathcal H_\xi(r_h)
		=\frac{r_h^{2}}{\Xi(r_h^{2}+a^{2})}\,M(r_h)
		=\frac{r_h(1-\Lambda r_h^{2}/3)}{2\Xi}~.
		\label{eq:AdS_GG_Hxi_h}
	\end{equation}
	
	The spherical result of Appendix~\ref{sec:sph-sym} summarized in the previous subsection motivates the following generalization. On each oblate surface $\mathcal S$ of constant $t$ and $r$, we \textit{define} the generalized Misner--Sharp charge associated with $\xi$ by the same sum, $\mathcal H_\xi(r)+\Delta_{\mathrm{Mink}}\mathcal H_\xi[\bar g](r)$, with both terms evaluated via the covariant surface integral~\eqref{eq:DeltaH} on the corresponding surface in their respective geometries. Over $\mathcal S$, the background charge~\eqref{eq:DeltaMinkHbarg} relative to Minkowski is given by~\cite{jaraba2026quasi}
	\begin{equation}
		\Delta_{\mathrm{Mink}}\mathcal H_\xi[\bar g](r)
		=\frac{\Lambda r(r^{2}+a^{2})}{6\Xi}~.
		\label{eq:DeltaMink_AdS_rot}
	\end{equation}
	At the horizon, this background charge equals~$-P_\Lambda V$, where $P_\Lambda=-\Lambda/(8\pi)$ is the cosmological pressure and $V=4\pi r_h(r_h^{2}+a^{2})/(3\Xi)$ is the Euclidean volume of the rotating horizon~\cite{parikh2006volume,ballik2013vector,cvetivc2011black}. Notably, whereas~$\Lambda r^3/6$, obtained in Eq.~\eqref{eq:DeltaMink_AdS}, is the usual Misner--Sharp mass of the pure maximally symmetric background, Eq.~\eqref{eq:DeltaMink_AdS_rot} is interpreted by our formalism as the corresponding generalized Misner--Sharp mass of the same spacetime evaluated over the oblate surface $\mathcal S$ rather than a spherical one.
	
	Summing Eqs.~\eqref{eq:AdS_GG_Hxi_h} and~\eqref{eq:DeltaMink_AdS_rot} at the horizon, the generalized Misner--Sharp mass takes the remarkably simple form
	\begin{equation}
		\boxed{
			\mathcal H_\xi(r_h)+\Delta_{\mathrm{Mink}}\mathcal H_\xi[\bar g](r_h)
			=\frac{r_h}{2} = U~.
		}
		\label{eq:AdS_rot_U}
	\end{equation}
	For a horizon over Minkowski, the background term vanishes and Eq.~\eqref{eq:AdS_rot_U} reduces to the rotating Minkowski result, whereas the nonrotating limit ($a=0$) recovers the spherically symmetric relation (see Appendices). Thus, Eq.~\eqref{eq:AdS_rot_U} unifies all previous cases and provides a covariant basis for identifying $U=r_h/2$ as the internal energy of rotating horizons on maximally symmetric backgrounds in the thermodynamic framework developed next.
	
	
	\section{Thermodynamics of Kerr--Schild horizons}
	\label{sec:quasi-local-KS-AdS}
	
	\subsection{Internal energy and enthalpy representations}
	\label{subsec:quasi-local-KS-AdS-U}
	
	In a recent work~\cite{campos2027quasilocal}, we generalized horizon thermodynamics to the Kerr--Newman black hole via the first law
	\begin{equation}
		\boxed{dU = T\,dS - P\,dV + X\,dY~,}
		\label{eq:1law_U}
	\end{equation}
	where $X\,dY$ is the shear work term, $Y$ is the eccentricity parameter of the horizon, and $X$ is its thermodynamic conjugate. These quantities satisfy the Smarr formula
	\begin{equation}
		\boxed{U = 2 T S - 3 P V~,}
		\label{eq:euler}
	\end{equation}
	as expected from Euler's theorem for the internal energy, given the scaling weights $[U] \sim L$, $[S] \sim L^2$, $[V] \sim L^3$, and $[Y] \sim L^0$ (where $L$ is a length scale).
	
	In this section, we demonstrate that this structure holds for arbitrary stationary Kerr--Schild horizons on maximally symmetric backgrounds with a G\"urses--G\"ursey profile~\eqref{eq:GG_profile_f}.
	
	For the spacetime with background~\eqref{eq:AdS_rot_bg} and a horizon at $r_h$, the standard Hawking temperature, entropy, and Euclidean volume are
	\begin{equation}
		\begin{split}
			T &= \frac{\Delta'_h}{4\pi(r_h^2+a^2)}~, \qquad
			S = \frac{\pi(r_h^2+a^2)}{\Xi}~,\\[4pt]
			V &= \frac{4\pi}{3\Xi}\,r_h(r_h^2+a^2)~,
		\end{split}
		\label{eq:TSV-KS-AdS}
	\end{equation}
	where $\Delta'_h \equiv \Delta'(r_h)$ with $\Delta(r) \equiv \bar\Delta_r - 2rM(r)$.
	Taking $U = r_h/2$ as the generalized internal energy, the Euler relation~\eqref{eq:euler} sets the quasi-local pressure as
	\begin{equation}
		P=\frac{\Delta'_h-r_h\Xi}{8\pi r_h(r_h^2+a^2)}~.
		\label{eq:P-KS-AdS}
	\end{equation}
	
	Expanding the differentials in the geometric parameters $(r_h, a, \Lambda, \Delta'_h)$, we find that the first law~\eqref{eq:1law_U} is satisfied for
	\begin{equation}
		Y=\frac{a}{r_h}\sqrt{\frac{1-\Lambda r_h^2/3}{\Xi}}~, \qquad
		X=-Y\left[\frac{r_h^2\left(\Delta'_h +2r_h\Xi\right)}{6(r_h^2+a^2)}\right]~,
		\label{eq:XY-KS-AdS}
	\end{equation}
	with $\Xi>0$ and $1-\Lambda r_h^2/3>0$ [equivalently $M(r_h)>0$ by Eq.~\eqref{eq:AdS_rot_horizon}].
	
	To show that $Y$ is an eccentricity parameter, it is sufficient to evaluate the surface $r=r_h$ in the Cartesian coordinates of the background. The coordinate transformation gives
	\begin{align}
		&x=\sqrt{\frac{r_h^2+a^2}{\Xi}}\sin\theta\cos\phi~, \qquad
		y=\sqrt{\frac{r_h^2+a^2}{\Xi}}\sin\theta\sin\phi~, \notag
		\\
		&z=r_h\cos\theta~,
	\end{align}
	which yields the ellipsoid
	\begin{equation}
		\frac{x^2+y^2}{(r_h^2+a^2)/\Xi}+\frac{z^2}{r_h^2}=1~,
		\label{eq:ellipsoid-AdS}
	\end{equation}
	whose Euclidean volume directly reproduces $V$ in Eq.~\eqref{eq:TSV-KS-AdS}. Its first and second eccentricities are, respectively,
	\begin{equation}
		\widetilde Y=\frac{a\sqrt{1-\Lambda r_h^2/3}}{\sqrt{r_h^2+a^2}}~, \qquad
		Y=\frac{a}{r_h}\sqrt{\frac{1-\Lambda r_h^2/3}{\Xi}}~,
	\end{equation}
	with $a \geq 0$ without loss of generality.
	Because $Y$ is dimensionless, it has zero Euler weight, and hence the product $XY$ does not contribute to the Euler relation~\eqref{eq:euler}.
	
	It is a well-known feature of black-hole thermodynamics with a pressure-volume term (spherically symmetric horizon thermodynamics~\cite{padmanabhan2002classical} and black-hole chemistry~\cite{kastor2009enthalpy,dolan2011pressure,dolan2012pdv,kubizvnak2012p,kubizvnak2017black,mann2025black}) that the volume is not an independent coordinate. In our framework, $V = V(S,Y)$. For that reason, it is more convenient to work in the enthalpy representation, $H \equiv U + PV$, with Euler relation
	\begin{equation}
		\boxed{H = 2 T S - 2 P V~.}
	\end{equation}
	In terms of the geometric parameters,
	\begin{equation}
		H=\frac{r_h}{2}+\frac{\Delta'_h-r_h\Xi}{6\Xi}
		=\frac{\Delta'_h +2r_h\Xi}{6\Xi}~.
		\label{eq:H-geom-KS-AdS}
	\end{equation}
	
	The Jacobian matrix of $(S,Y,P)$ with respect to $(r_h,a,\Lambda,\Delta'_h)$ has maximal rank, as follows from
	\begin{equation}
		\frac{\partial(S,Y,P)}{\partial(r_h,a,\Delta'_h)}
		=\frac{\sqrt{1-\Lambda r_h^2/3}}{4r_h^3\Xi^{5/2}}\neq 0~.
		\label{eq:jacobian-KS-AdS}
	\end{equation}
	Hence, $(S,P,Y)$ constitutes a set of independent thermodynamic coordinates, and $H$ is a well-defined, single-valued function of these variables:
	\begin{equation}
		H(S,P,Y)=\sqrt{\frac{S}{\pi(1+Y^2)}}\left(\frac12+\frac43PS\right)~,
		\label{eq:H-SPY-KS-AdS}
	\end{equation}
	satisfying the first law
	\begin{equation}
		\boxed{dH=T\,dS+V\,dP+X\,dY~.}
		\label{eq:1st-law-H-KS-AdS}
	\end{equation}
	The equations of state follow directly as
	\begin{align}
		T(S,P,Y) &= \left(\frac{\partial H}{\partial S}\right)_{P,Y}
		=\frac{1+8PS}{4\sqrt{\pi S(1+Y^2)}}~,
		\label{eq:T-H-KS-AdS}\\
		V(S,Y) &= \left(\frac{\partial H}{\partial P}\right)_{S,Y}
		=\frac{4S}{3}\sqrt{\frac{S}{\pi(1+Y^2)}}~,
		\label{eq:V-H-KS-AdS}\\
		X(S,P,Y) &= \left(\frac{\partial H}{\partial Y}\right)_{S,P}
		=-\frac{YH}{1+Y^2}~.
		\label{eq:X-H-KS-AdS}
	\end{align}
	Remarkably, Eqs.~\eqref{eq:H-SPY-KS-AdS} and~\eqref{eq:T-H-KS-AdS}--\eqref{eq:X-H-KS-AdS} retain the same functional form as those obtained specifically for Kerr--Newman~\cite{campos2027quasilocal}. For cosmological horizons in de Sitter space, where $\Delta'_h<0$, the same algebraic relations hold with $T=\kappa/(2\pi)<0$.
	
	\subsection{The Kerr--AdS limit}
	\label{subsec:Kerr-AdS-limit}
	
	In this subsection, we specialize to the Kerr--AdS spacetime, obtained by setting $M(r)=m$ to a constant mass parameter with $\Lambda=-3/l^2<0$, and compare the generalized horizon thermodynamics with existing Kerr--AdS thermodynamic frameworks. We first consider Hawking's prescription~\cite{hawking1999rotation,campos2024generating}, for which the energy and angular momentum are
	\begin{equation}
		M_H=\frac{m}{\Xi}~, \qquad J=\frac{ma}{\Xi^2}~.
		\label{eq:Hawking-mass-angular-momentum}
	\end{equation}
	Measured relative to the frame rotating at infinity, the horizon angular velocity is $\Omega_H = a\Xi/(r_h^2 + a^2)$, while the volume $V$, the temperature $T$, and the entropy $S$ coincide with those in Eq.~\eqref{eq:TSV-KS-AdS}. The corresponding differential relation is
	\begin{equation}
		dM_H=T\,dS+\Omega_H\,dJ+V\,dP_\Lambda+\frac{M_H}{2\Xi}\,d\Xi~,
		\label{eq:Hawking-first-law}
	\end{equation}
	which differs from a first law by the last term. Nevertheless, the relation
	\begin{equation}
		U=M_H-\Omega_H J-P_\Lambda V
		\label{eq:U-Hawking-KAdS}
	\end{equation}
	exactly reproduces the internal energy. Since $M_H$ does not define a standard thermodynamic potential, Eq.~\eqref{eq:U-Hawking-KAdS} is more properly understood as a Legendre-type transformation.
	
	Taking the differential of Eq.~\eqref{eq:U-Hawking-KAdS} and using Eq.~\eqref{eq:Hawking-first-law}, we obtain
	\begin{equation}
		dU=T\,dS-J\,d\Omega_H-P_\Lambda\,dV+\frac{M_H}{2\Xi}\,d\Xi~.
	\end{equation}
	Comparison with the quasi-local first law then yields
	\begin{equation}
		-P_{\mathrm{rot}}\,dV+X\,dY=-J\,d\Omega_H+\frac{M_H}{2\Xi}\,d\Xi~,
		\label{eq:work-Hawking-KAdS}
	\end{equation}
	where the rotational pressure is given by
	\begin{equation}
		P_{\mathrm{rot}} \equiv P - P_\Lambda = -\frac{a^2(1 + r_h^2/l^2)}{8\pi r_h^2(r_h^2 + a^2)}~.
	\end{equation}
	
	We next consider the standard Kerr--AdS thermodynamic prescription~\cite{caldarelli2000thermodynamics,campos2024generating,gibbons2005first}, characterized by
	\begin{equation}
		M_U=\frac{m}{\Xi^2}~, \qquad
		V_U=V+\frac{4\pi}{3}a^2M_U~,
		\label{eq:usual-KAdS-variables}
	\end{equation}
	together with the same angular momentum $J$ and the angular velocity $\Omega = \Omega_H + a/l^2$ of Eq.~\eqref{eq:AdS_rot_generator}, measured relative to a static frame at infinity~\cite{gibbons2005first}.
	In this case, a first law is satisfied in the form
	\begin{equation}
		dM_U=T\,dS+\Omega\,dJ+V_U\,dP_\Lambda~.
		\label{eq:usual-KAdS-first-law}
	\end{equation}
	Although a Legendre transform of $M_U$ would involve the thermodynamic volume $V_U$, the quasi-local internal energy is given instead by
	\begin{equation}
		U=M_U-\Omega J-P_\Lambda V~.
		\label{eq:U-usual-KAdS}
	\end{equation}
	Taking the differential of Eq.~\eqref{eq:U-usual-KAdS} and using Eq.~\eqref{eq:usual-KAdS-first-law}, we obtain
	\begin{equation}
		dU=T\,dS-J\,d\Omega-P_\Lambda\,dV+(V_U-V)\,dP_\Lambda~.
	\end{equation}
	Comparison with the quasi-local first law therefore gives
	\begin{equation}
		-P_{\mathrm{rot}}\,dV+X\,dY=-J\,d\Omega+(V_U-V)\,dP_\Lambda~.
		\label{eq:work-usual-KAdS}
	\end{equation}
	Equations~\eqref{eq:U-usual-KAdS} and~\eqref{eq:work-usual-KAdS} show that, unlike in pure Kerr~\cite{campos2027quasilocal}, the quasi-local framework is genuinely distinct from standard Kerr--AdS thermodynamics, as it does not reduce to an ordinary Legendre transformation followed by a reparameterization of the rotational work.
	
	Rotating horizon thermodynamics reveals an unexpected connection between these two Kerr--AdS descriptions. In Hawking's prescription, the term proportional to $d\Xi$ in Eq.~\eqref{eq:work-Hawking-KAdS} is the obstruction to the first law in Eq.~\eqref{eq:Hawking-first-law}. In standard Kerr--AdS thermodynamics, the corresponding term in Eq.~\eqref{eq:work-usual-KAdS} is $(V_U-V)\,dP_\Lambda$, encoding the mismatch between the thermodynamic and geometric volumes required to close the first law (a discrepancy that has been widely debated in the literature~\cite{campos2025black,campos2026quantum,kubizvnak2012p,kubizvnak2017black,cvetivc2011black,dolan2011compressibility,dolan2012pdv,parikh2006volume,ballik2013vector,campos2024generating}). In both frameworks, these familiar tensions between geometry and thermodynamic interpretation emerge precisely as the extra contribution to the rotational work needed to recover $-P_{\mathrm{rot}}\,dV+X\,dY$, the part of the work in the first law directly associated with the horizon's oblate geometry.
	
	\subsection{Shear deformation of the horizon}
	\label{subsec:shear-KS-AdS}
	
	Incorporating rotation into the horizon thermodynamics of stationary Kerr--Schild geometries on maximally symmetric backgrounds requires introducing an eccentricity parameter $Y$ into the thermodynamic state space. We now show that $\delta Y$ generates a genuine shear deformation of the horizon, establishing $X\,dY$ as shear work in the first laws~\eqref{eq:1law_U} and~\eqref{eq:1st-law-H-KS-AdS}. To this end, we analyze the variation of the two-dimensional induced metric $q_{AB}$ on the horizon. Using Eqs.~\eqref{eq:TSV-KS-AdS} and~\eqref{eq:XY-KS-AdS}, its components in spheroidal coordinates can be written as
	\begin{align}
		q_{\theta\theta} &= \frac{\rho_h^2}{\Delta_\theta}
		= \frac{S}{\pi}\,\frac{1+\sigma+Y^2\cos^2\theta}{1+\sigma+Y^2(1+\sigma\sin^2\theta)}~, \notag\\
		q_{\phi\phi} &= \frac{(r_h^2+a^2)^2\Delta_\theta\sin^2\theta}{\rho_h^2\Xi^2}
		= \frac{S^2\sin^2\theta}{\pi^2\,q_{\theta\theta}}~,
		\label{eq:q-horizon-KS-AdS}
	\end{align}
	where $\sigma \equiv -\Lambda S/(3\pi)$ and $\rho_h^2 = r_h^2 + a^2\cos^2\theta$. The metric determinant is therefore $q = q_{\theta\theta}q_{\phi\phi} = (S^2/\pi^2)\sin^2\theta$, which depends exclusively on $S$ and $\theta$, being independent of both $Y$ and $\Lambda$.
	
	Under a variation at fixed $(S,P,\Lambda)$, the first law~\eqref{eq:1st-law-H-KS-AdS} reduces to $\delta H = X\,\delta Y$, while the horizon metric varies as \mbox{$\delta q_{AB} = (\partial q_{AB}/\partial Y)_{S,\Lambda}\,\delta Y$}. By Jacobi's formula, $q^{AB}\delta q_{AB} = (\partial\ln q/\partial Y)_{S,\Lambda}\,\delta Y = 0$, showing that the trace of this deformation vanishes.
	Consequently, $\delta Y$ generates a symmetric, traceless (shear) deformation across the space of equilibrium horizons~\cite{poisson2004relativist}.
	Moreover, since $1+\sigma=(1-\Lambda r_h^2/3)/\Xi>0$, it follows directly from Eq.~\eqref{eq:q-horizon-KS-AdS} that, away from the poles ($\sin\theta\neq 0$), one has $(\partial q_{\theta\theta}/\partial Y)_{S,\Lambda}<0$ and $(\partial q_{\phi\phi}/\partial Y)_{S,\Lambda}>0$. Thus, meridional distances contract while azimuthal distances expand, revealing an oblate distortion at fixed horizon area.
	
	\section{Final Remarks}
	\label{sec:final_remarks}
	
	In this Letter, we have extended horizon thermodynamics to rotating Kerr--Schild horizons on maximally symmetric backgrounds (AdS, Minkowski, and de Sitter) with an arbitrary radial mass function by incorporating into the first law the shear work $X\,dY$ arising from a variation in the horizon eccentricity~$Y$. Grounding the internal energy in the covariant phase space formalism restricted to the Einstein--Hilbert sector yields a generalized Misner--Sharp mass that takes the simple form $U = r_h/2$ on the horizon, and the resulting enthalpy and equations of state retain the same functional form regardless of the sign of~$\Lambda$. This construction directly generalizes Ref.~\cite{campos2027quasilocal}, which develops the quasi-local thermodynamics of Kerr--Newman black holes.
	
	As a concrete benchmark, we analyzed the Kerr--AdS spacetime.
	Applying the framework to other horizons in the same geometric class (such as Kerr--Newman--(A)dS and rotating regular (A)dS black holes) is straightforward and offers a natural next step.
	In particular, it is worth exploring possible connections between this quasi-local formulation, black-hole chemistry~\cite{kubizvnak2017black,mann2025black}, and the Euclidean formalism via the quantum-statistical relation~\cite{gibbons1977action,gibbons1978black,campos2026quantum}.
	Finally, since we have restricted attention to four dimensions for simplicity, extending the construction to higher-dimensional rotating horizons is another interesting direction for future work.

	\section*{Acknowledgments}
	T.~L.~C. acknowledges the support of Funda\c{c}\~ao Carlos Chagas Filho de Amparo \`{a} Pesquisa do Estado do Rio de Janeiro (FAPERJ) -- Brazil, Grant Nos.~E-26/202.775/2026 and 202.776/2026.


	\appendix
	
	\section{Rotating horizon over Minkowski}
	\label{sec:rot-mink}
	
	Consider a Kerr--Schild metric $g_{\mu\nu}=\eta_{\mu\nu}+f k_\mu k_\nu$ on a Minkowski background. In oblate spheroidal coordinates $(t,r,\theta,\phi)$, the background metric is
	\begin{equation}
		d\bar{s}^{2} =-dt^{2}+\frac{\rho^{2}}{r^{2}+a^{2}}\,dr^{2}+\rho^{2}\,d\theta^{2}+(r^{2}+a^{2})\sin^{2}\theta\,d\phi^{2}~, \label{Mink}
	\end{equation}
	and the null one-form $k_\mu$ is given by
	\begin{equation}
		k_{\mu}dx^{\mu}=dt+\frac{\rho^{2}}{r^{2}+a^{2}}\,dr-a\sin^{2}\theta\,d\phi~,
	\end{equation}
	where $\rho^{2}=r^{2}+a^{2}\cos^{2}\theta$ and $a$ is the rotation parameter. Several stationary, axisymmetric black holes belong to the G\"urses--G\"ursey family, for which $f(r,\theta)$ is given by Eq.~\eqref{eq:GG_profile_f}.
	
	Since $g^{rr}=(r^{2}+a^{2})/\rho^{2}-f$, the horizon condition $g^{rr}(r_h)=0$ gives
	\begin{equation}
		2r_hM(r_h)=r_h^{2}+a^{2}~.
		\label{eq:GG_horizon}
	\end{equation}
	We choose the Killing field $\xi$ that generates this horizon,
	\begin{equation}
		\xi=t+\Omega\varphi~, \quad
		t=\partial_t~, \quad \varphi=\partial_\phi~, \quad
		\Omega=\frac{a}{r_h^{2}+a^{2}}~.
		\label{eq:GG_generator}
	\end{equation}
	
	By linearity in $\xi$, the Hamiltonian charge in Eq.~\eqref{eq:DeltaH} is the combination of the energy $\Delta_{\mathrm{Mink}}\mathcal E_{\mathrm{GG}} \equiv \Delta_{\mathrm{Mink}}\mathcal H_t$ and angular momentum $\Delta_{\mathrm{Mink}}\mathcal J_{\mathrm{GG}} \equiv -\Delta_{\mathrm{Mink}}\mathcal H_\varphi$ calculated in Ref.~\cite{jaraba2026quasi},
	\begin{align}
		\Delta_{\mathrm{Mink}}\mathcal H_\xi(r)
		&=\Delta_{\mathrm{Mink}}\mathcal E_{\mathrm{GG}}(r)-\Omega\Delta_{\mathrm{Mink}}\mathcal J_{\mathrm{GG}}(r) \notag\\
		&=(1-a\Omega)M(r) \notag\\
		&\hspace{-1.7cm}+\frac{\Omega(r^{2}+a^{2})-a}{2a^{2}}
		\left[(r^{2}+a^{2})\arctan(a/r)-ar\right]M'(r)~,
		\label{eq:GG_Hxi}
	\end{align}
	which takes the integration surface $\mathcal S$ to be the oblate spheroid of constant $t$ and $r$.
	
	Equation~\eqref{eq:GG_generator} implies \mbox{$\Omega(r_h^{2}+a^{2})-a=0$}, so the term proportional to $M'(r_h)$ vanishes at the horizon. Using Eq.~\eqref{eq:GG_horizon}, we obtain the quasi-local charge
	\begin{equation}
		\boxed{\Delta_{\mathrm{Mink}}\mathcal H_\xi(r_h)
			=\frac{r_h}{2} = U~,}
		\label{eq:GG_horizon_energy}
	\end{equation}
	which remarkably takes the same simple form as the Misner--Sharp mass of spherically symmetric horizons. Equation~\eqref{eq:GG_horizon_energy} is a fundamental result of~\cite{campos2027quasilocal}, which justified, within covariant phase space, the development of a quasi-local thermodynamics of Kerr--Newman black holes that identified $U$ as the internal energy.
	
	\section{Spherically symmetric horizon over (A)dS}
	\label{sec:sph-sym}
	
	Consider a static, spherically symmetric metric written in generalized Kerr--Schild form over a maximally symmetric background $\bar g_{\mu\nu}$, $g_{\mu\nu}=\bar g_{\mu\nu}+f(r)\,k_\mu k_\nu$. In static spherical coordinates $(t,r,\theta,\phi)$, the background metric is given by
	\begin{equation}
		d\bar{s}^{2} =-\left(1-\frac{\Lambda r^{2}}{3}\right)dt^{2}+\left(1-\frac{\Lambda r^{2}}{3}\right)^{-1}dr^{2}+r^{2}d\Omega^{2}~, \label{eq:AdS_sph_bg}
	\end{equation}
	and the radial null geodesic one-form is
	\begin{equation}
		k_{\mu}dx^{\mu} =dt+\left(1-\frac{\Lambda r^{2}}{3}\right)^{-1}dr~,
	\end{equation}
	Since \mbox{$g^{rr}=1-\Lambda r^{2}/3-f(r)$,} a horizon satisfies $g^{rr}(r_h)=0$, and hence
	\begin{equation}
		f(r_h)=1-\frac{\Lambda r_h^{2}}{3}~.
		\label{eq:AdS_sph_horizon}
	\end{equation}
	
	Choosing the timelike Killing generator $\xi=\partial_t$ and integrating Eq.~\eqref{eq:DeltaH} over a sphere $\mathcal S$ of constant $t$ and $r$, one finds that the quasi-local charge measured relative to the background $\bar g_{\mu\nu}$ is~\cite{jaraba2026quasi}
	\begin{equation}
		\Delta_{\bar g}\mathcal H_t[g](r)=\frac{r}{2}\,f(r)-\frac{\Lambda r^{3}}{6}~,
		\label{eq:DeltaAdS_sph}
	\end{equation}
	which does not coincide with the Misner--Sharp mass,
	\begin{equation}
		M_{\mathrm{MS}}[g](r) = \frac{r}{2}\left(1 - g^{rr}\right) = \frac{r}{2}\left[f(r) + \frac{\Lambda r^{2}}{3}\right]~.
		\label{eq:MSmass}
	\end{equation}
	Hence, the configuration with $\Lambda\neq 0$ is not as straightforward as a horizon over Minkowski.
	
	Let us apply the regularized prescription of Eq.~\eqref{eq:regularized-H}. 
	First, we use the Kerr--Schild representation of $\bar g_{\mu\nu}$ on a Minkowski background, $\bar g_{\mu\nu}=\eta_{\mu\nu}+f_{\bar g}(r)\,k^{\bar g}_\mu k^{\bar g}_\nu$, with $f_{\bar g}(r)=\Lambda r^{2}/3$ and $k^{\bar g}_\mu dx^\mu=d\bar t+dr$, where \mbox{$d\bar t = dt + [\Lambda r^2/(3-\Lambda r^2)]\,dr$} (so that $\partial_{\bar t} = \partial_t$).
	Evaluating Eq.~\eqref{eq:DeltaH} for $\bar g_{\mu\nu}$ relative to Minkowski yields the pure background charge
	\begin{equation}
		\Delta_{\mathrm{Mink}}\mathcal H_t[\bar g](r)=\frac{\Lambda r^{3}}{6}~.
		\label{eq:DeltaMink_AdS}
	\end{equation}
	The additive regularization yields
	\begin{equation}
		\mathcal H_t(r)=\Delta_{\bar g}\mathcal H_t[g](r)+\Delta_{\mathrm{Mink}}\mathcal H_t[\bar g](r)=\frac{r}{2}\,f(r)~.
		\label{eq:H_reg_sph_AdS}
	\end{equation}
	
	Evaluating the regularized charge~\eqref{eq:H_reg_sph_AdS} at the horizon via Eq.~\eqref{eq:AdS_sph_horizon} gives
	\begin{equation}
		\mathcal H_t(r_h)=\frac{r_h}{2}-\frac{\Lambda r_h^{3}}{6}=\frac{r_h}{2}+P_\Lambda V~,
		\label{eq:H_reg_sph_AdS_horizon}
	\end{equation}
	where $P_\Lambda=-\Lambda/(8\pi)$ is the cosmological pressure and $V=4\pi r_h^{3}/3$ is the Euclidean horizon volume.
	
	Notice that $\mathcal H_t(r)$ also does not yet coincide with the Misner--Sharp mass~\eqref{eq:MSmass}. Instead, recognizing Eq.~\eqref{eq:DeltaMink_AdS} as the Misner--Sharp mass of the pure background, $M_{\mathrm{MS}}[\bar g](r)=\Lambda r^{3}/6$, Eq.~\eqref{eq:H_reg_sph_AdS} represents precisely the difference between the two,
	\begin{equation}
		\mathcal H_t(r)=M_{\mathrm{MS}}[g](r)-M_{\mathrm{MS}}[\bar g](r)~.
		\label{eq:H_reg_MS_diff}
	\end{equation}
	To recover the Misner--Sharp mass of $g_{\mu\nu}$, one must therefore add the background contribution~\eqref{eq:DeltaMink_AdS} to the regularized charge:
	\begin{align}
		M_{\mathrm{MS}}[g](r)&=\mathcal H_t(r)+\Delta_{\mathrm{Mink}}\mathcal H_t[\bar g](r)~.
		\label{eq:MS_from_AdS}
	\end{align}
	At the horizon, from Eq.~\eqref{eq:AdS_sph_horizon}, the cosmological term $P_\Lambda V$ is canceled in Eq.~\eqref{eq:H_reg_sph_AdS_horizon} and yields the internal energy
	\begin{equation}
		\boxed{\mathcal H_t(r_h)+\Delta_{\mathrm{Mink}}\mathcal H_t[\bar g](r_h) = \frac{r_h}{2} = U~.}
		\label{eq:HtplusDelta_Mink}
	\end{equation}
	If the background is Minkowski instead, then the second term on the left-hand side is $\Delta_{\mathrm{Mink}} \mathcal H_t [\mathrm{Mink}]$, which vanishes from Eq.~\eqref{eq:DeltaMinkHbarg}. As noted below Eq.~\eqref{eq:DeltaMinkHbarg}, we have $\Delta_{\mathrm{Mink}} \mathcal H_t (r_h) = \mathcal H_t (r_h)$. Hence, Eq.~\eqref{eq:HtplusDelta_Mink} extends the nonrotating limit of Eq.~\eqref{eq:GG_horizon_energy} to a spherically symmetric horizon over (A)dS.
	
\end{document}